\documentclass[11pt]{article}
\usepackage[margin=1in]{geometry}
\usepackage{amsmath,amssymb}
\usepackage{booktabs}
\usepackage{hyperref}
\usepackage[T1]{fontenc}
\usepackage{lmodern}

\title{Pushdown Is Not Free: A Small-Scale Measurement of\ Storage-Side PII Redaction in Text-Cleaning Pipelines}
\author{Feilian Huang\ \textit{Independent Researcher}}
\date{}

\begin{document}
\maketitle

\begin{abstract}
Text-cleaning pipelines for LLMs increasingly face a compliance requirement: PII must be redacted before raw documents leave storage. The cheapest placement that satisfies it pushes only the redaction step onto storage nodes. We measure that minimum price on a FineWeb-style pipeline (20k documents, synthetic PII at three densities, n=3 per cell, n=6 for the d10 pull-everything baseline): redaction-only pushdown costs 1.19x time-to-ready at a 25\% storage CPU quota under sequential execution, and 0.95x with chunked streaming, while pushing the whole pipeline costs 3.45x at the same quota. A calibration of the CPU throttler shows it grants more CPU than the nominal quota (effective quota 0.29 at nominal 0.25); refit on effective quotas, the pipeline's compute intensity is 9.6~s/MB, and a first-order model shows full pushdown cannot win above about 0.90~Mbps at 52\% effective quota (nominal 50\%). The redactor matters more than the placement: replacing regex redaction with NER redaction (Presidio) costs 54x the pull-everything baseline. Code, data, and analysis scripts are public; every number in this paper is generated by the repository's scripts.
\end{abstract}

\section{Introduction}

Modern LLM datasets are built by cleaning web-scale text with heuristic quality filters, language identification, PII scrubbing, and deduplication, as in the DataTrove/FineWeb pipeline~\cite{penedo2024fineweb}. In the standard architecture this work runs on a compute cluster after raw data has been pulled across the network, while storage-node CPUs sit largely idle. Pushdown moves per-document cleaning steps onto storage nodes, so that only cleaned data crosses the network and sensitive content never leaves storage unredacted. Pushdown has been studied for adjacent problems: training-time image preprocessing on object stores~\cite{petrescu2024hapi,wang2024sophon}, computation offloading to disaggregated NVMe-oF storage~\cite{moon2026offloadfs}, and query pushdown to S3~\cite{yu2020pushdowndb,yang2021flexpushdowndb,yang2024flexpushdowndb}. It has not, to our knowledge, been measured for text-cleaning pipelines, whose workload shape differs: filter rates on pre-cleaned corpora are low, regex and language-identification steps are CPU-heavy per byte; the sha256 hashing inside global deduplication is itself pushable, but its cross-shard comparison must stay centralized.

The performance case for pushdown in this setting is weak, and this paper does not try to rescue it. The case that remains is compliance: when regulation or policy requires that raw documents never leave storage before redaction, some pushdown is mandatory, and the question becomes what the cheapest compliant placement costs. That is the question we measure. The minimal compliant placement pushes only the redaction step (scheme R); pushing the whole pipeline (scheme C) is the natural but expensive alternative. Our headline result is the price of the guarantee itself: 1.19x time-to-ready at a 25\% storage CPU quota under sequential execution (0.95x with chunked streaming, Section~\ref{sec:compliance}), against 3.45x for full pushdown at the same quota.

This paper reports a small, single-machine measurement of that setting. At the project outset we wrote down four hypotheses (H1--H4, Section~\ref{sec:hypotheses}) in an internal plan; they were not publicly registered. After early results showed no performance advantage for full pushdown, we added the compliance analysis; that analysis is exploratory and was not planned in advance. A revision of this paper corrected two analysis errors in the original: the CPU throttler used to enforce storage quotas grants 15--29\% more CPU than the nominal quota, so all quota-dependent fits are reported on calibrated effective quotas (Section~\ref{sec:model}), and the decomposition of full pushdown's premium is measured against a matched no-MinHash baseline rather than inferred from profiling shares (Section~\ref{sec:full}).

Our contributions are:
\begin{enumerate}
\item A pushdown benchmark harness with declarative pipeline specs, pluggable storage backends, and a per-document output-hash correctness check across placement schemes.
\item A 69-run measurement (65 analyzed): an 11-cell matrix (pull-everything, full pushdown at three storage CPU quotas, same-region CPU cluster) with n=3 repeats per cell (n=6 for the d10 pull-everything baseline), a redaction-only pushdown study (5 cells with n=3 repeats, plus one unthrottled R run), a matched no-MinHash baseline (n=3), a chunked streaming R measurement (n=3), and 7 variant runs on d10 at 25\% quota (Section~\ref{sec:variants}), on a PII-redaction pipeline with three injected PII densities.
\item A first-order cost model (Section~\ref{sec:model}), fit on calibrated effective quotas, that explains the measurements and gives a break-even condition for pushdown in terms of compute intensity, byte reduction, bandwidth, and quota.
\item The measured minimum time premium for storage-side PII redaction (scheme R), together with an explicit threat model, a quantified false-positive rate for the phone regex, and the limits of what the guarantee covers.
\end{enumerate}

\section{Design}

\subsection{Placement schemes}

\begin{itemize}
\item \textbf{A (pull everything):} the compute cluster reads all raw documents from storage and runs the full pipeline locally. This is the status quo.
\item \textbf{C (full pushdown):} every per-document step runs on the storage side and only its output crosses the network. Storage CPU is throttled to 10\%, 25\%, or 50\% to model a quota, since production storage nodes must reserve cycles for foreground I/O.
\item \textbf{E (same-region CPU cluster):} the pipeline runs on unthrottled CPUs in the same region as the data, modeled with a 10~Gbps link. This moves compute to the data without changing the storage software.
\item \textbf{R (redaction-only pushdown):} only \texttt{pii\_redact} runs on the storage side under the CPU quota; redacted documents are pulled and the remaining steps run on compute. This is the minimal placement that satisfies the compliance requirement in Section~\ref{sec:compliance}.
\end{itemize}

For analysis we also run \textbf{A\_no\_mh}, scheme A with the \texttt{minhash\_sign} step removed (n=3, d10). It is not a placement scheme; it is the matched baseline that lets us decompose C's premium without confounding from work A performs but V1 does not (Section~\ref{sec:full}).

R redacts before \texttt{rule\_filter} rather than after it (in A, filtering runs before redaction), so \texttt{[REDACTED]} tokens can change the uppercase/symbol ratios of borderline documents. The outputs therefore differ slightly: identical to A on d01, one document different on d10, ten documents different on d30. R is internally hash-consistent across its runs and passes the per-tier correctness gate; the difference is a disclosed filter-order effect, not a correctness failure. Pushing \texttt{rule\_filter} (about 1\% of CPU) alongside redaction preserves A's filter order and gives byte-identical outputs at small extra cost; we measured that variant (V2, Section~\ref{sec:variants}): $310.5 \pm 66.6$~s against R's $286.5 \pm 5.0$~s, byte-identical with A on all three runs.

A split scheme (D: MinHash signatures on storage, LSH bucketing on compute) and column pruning are not measured here (Section~\ref{sec:conclusion}).

\subsection{Pipeline}

The pipeline is a FineWeb-style local cleaning pipeline:
\begin{enumerate}
\item \texttt{rule\_filter}: Gopher/FineWeb-style heuristics (length, symbol ratio, uppercase ratio).
\item \texttt{language\_id}: keep documents classified as English with confidence above 0.9.
\item \texttt{pii\_redact}: regex redaction of email addresses, US phone numbers, and US SSNs, each replaced with \texttt{[REDACTED]} (verbatim patterns in Section~\ref{sec:setup}).
\item \texttt{minhash\_sign}: 128-permutation MinHash signatures (computed on storage in C, on compute in A).
\item \texttt{exact\_dedup}: global exact deduplication. The sha256 hashing is itself pushable to storage, but the step runs on compute in every scheme because the cross-shard comparison is centralized.
\end{enumerate}

Signatures are computed in both schemes but consumed in neither: they are written to sidecar files in C (about 570~B per document compressed, roughly 11~MB per tier) that never cross the network, and in A they are computed and discarded. No step consumes them, because step~5 is exact rather than near-duplicate deduplication (sha256 of the text); the signatures exist for a future scheme-D-style LSH step that is not measured here. In a real FineWeb-style flow the signatures would be consumed, and a split scheme that computes them on storage but buckets them on compute would have to ship them across the network: at about 570~B per signature against about 1.25~KB per compressed document, the signatures are nearly half the document size, so moving them would erase most of the byte saving that pushdown is meant to provide. Their compute cost is included in both schemes' CPU time, and Table~\ref{tab:tier}'s byte counts correctly exclude them.

All runs use seed 42. Outputs are sorted by document id and hashed per document.

\subsection{PII injection}

We inject synthetic PII (no real personal data) into a shared base of 20k FineWeb documents at three densities: d01 (1\% of documents, 208 instances), d10 (10\%, 1,970 instances), and d30 (30\% of documents, 1--3 per document, 12,001 instances). Before injection, we replaced 3,076 naturally occurring matches of the pipeline's own regexes with \texttt{[PRECLEARED]}, so that redaction counts reflect only injected instances: 1,206 email matches (39.2\%), 1,868 phone matches (60.7\%), and 2 SSN matches (0.1\%), across 1,609 documents (\texttt{scripts/62\_pii\_threat\_model.py}). The replacement shortens the corpus by 15,050 characters (0.025\% of 59.8M), so it does not materially change the redaction step's cost, which is dominated by scanning the full text; what it changes is attribution. Reported redaction counts therefore understate the volume a real deployment would see by about 0.15 natural matches per document. The phone pattern matches any 10-digit number; a manual audit of 200 sampled phone matches in the pre-replacement text finds 8 false positives (4.0\%, Wilson 95\% CI [2.0\%, 7.7\%]): six ISBN fragments, one git Unix timestamp, and one product item code (\texttt{reports/phone\_fp\_manual200\_verdicts.jsonl}). The effect on filtering is small: the \texttt{[REDACTED]} replacements flip the \texttt{rule\_filter} decision on 5 of 20k documents (0.025\%), all from keep to drop, because \texttt{[REDACTED]} is fully uppercase and pushes borderline documents over the 20\% uppercase threshold. A build-time check runs \texttt{pii\_redact} over each tier and confirms that the redaction count equals the injected count and that no regex match remains.

Because injected PII is generated to match the pipeline's regexes, this check verifies the plumbing, not the redaction method's recall on real PII (Section~\ref{sec:compliance}).

\subsection{Experimental setup}
\label{sec:setup}

Storage and compute run as co-located processes on one machine. 69 runs were executed on a 2-vCPU AMD EPYC 9D25 machine with 7.7~GiB RAM, no swap, Linux 7.0.0-38-generic (x86\_64), Python 3.12.3, of which 65 are analyzed (Section~\ref{sec:full}). The pipeline is single-threaded per document with one worker process per input chunk (each run used one 20k-document chunk, so one process): A and E run unthrottled and use the full core. For C, the storage worker is a single \texttt{\_worker.py} process per node (one node in every run), wrapped with \texttt{cpulimit -l N} without the \texttt{-i} flag, which is moot for a single-process worker; N is the percent of a single core (e.g., \texttt{-l 25} caps the worker at 25\% of one core, i.e., quota $q = 0.25$). A synthetic calibration shows \texttt{cpulimit} grants 15--29\% more CPU than the nominal quota (Section~\ref{sec:model}); every run's JSON records which throttler it used.

Reproducibility details. Language identification uses the \texttt{langdetect} library with a fixed seed, scoring the first 2,000 characters and keeping English at confidence at least 0.9. The rule-filter thresholds are at least 50 words, at most 10\% symbol characters, and at most 20\% uppercase characters. The three redaction regexes are, verbatim: email \verb|[A-Za-z0-9._%+-]+@[A-Za-z0-9.-]+\.[A-Za-z]{2,}|, US phone \verb|(?<!\d)(?:\+1[-.\s]?)?(?:\(?\d{3}\)?[-.\s]?)\d{3}[-.\s]?\d{4}(?!\d)|, and US SSN \verb|(?<!\d)\d{3}-\d{2}-\d{4}(?!\d)|. MinHash uses 128 permutations over 5-word shingles with seed 42. Input and all outputs are gzip-compressed JSONL. Run order was not randomized for the main A/C/E matrix and the page cache was not controlled (warm after the first run touching a file). The R repeat batch used seed-7 randomized run order; the A\_no\_mh repeats ran back-to-back without cache control (Section~\ref{sec:limitations}).

Transfer time is computed from a bandwidth model: 100~Mbps for the cross-cloud path used by A and C, and 10~Gbps for E. The modeled transfer time is computed after each run as \texttt{bytes\_served} / \texttt{bandwidth} and added to the measured wall times ($\text{time\_to\_ready} = \text{storage\_wall} + \text{transfer\_time} + \text{compute\_wall}$); it is not injected during the run (e.g., via sleep). Storage work, transfer, and compute are treated as sequential, with no overlap; Section~\ref{sec:compliance} discusses pipelining. All schemes share the same model, so ratios between schemes are internally consistent, but absolute times do not transfer to real clouds.

The main matrix has 11 cells: A, C at 25\% quota, and E once per tier (9 runs), plus C at 10\% and 50\% quota on d10 (2 runs). Each cell was repeated twice more (n=3 total) with 95\% CIs from $t=4.303$; the d10 A cell was extended to n=6 (95\% CIs from $t=2.571$) after three first-attempt repeats were quarantined (see below). Scheme R ran in 5 cells (d01/d10/d30 at 25\% quota, d10 at 10\% and 50\% quota) with n=3 repeats per cell, plus one unthrottled R run on d10, so R ratios have 95\% CIs. The matched A\_no\_mh baseline ran n=3 on d10, and the chunked streaming R ran n=3 on d10 at 25\% quota. 69 runs executed in all; 65 analyzed: the three original d10 C-q25 repeats were replaced by three clean \texttt{cpulimit} re-runs after one original repeat used a fallback 100~ms SIGSTOP/SIGCONT duty-cycle throttler (Appendix~\ref{sec:appendix-throttler}); three first-attempt d10 A repeats were quarantined and re-run cleanly after concurrent unthrottled probe processes on the shared VM inflated their wall times by 15--55\% (the quarantined runs are retained in \texttt{experiments/quarantine/} and excluded from all analysis); and 7 variant runs were added (Section~\ref{sec:variants}). Input is chunked gzip JSONL in all runs.

The correctness check groups runs by tier. Within each tier, A, C, and E produce identical per-document output hashes (R differs slightly, Section~2.1); across the matrix runs there are exactly three distinct hashes, one per tier. A\_no\_mh's per-document text hashes match A's exactly, as expected: MinHash only writes sidecar files and does not touch document text.

\section{A First-Order Cost Model}
\label{sec:model}

Let $B$ be input bytes, $\rho$ the fraction of bytes that survive the per-document steps, $\beta$ the cross-region bandwidth, $W$ the CPU time of the per-document steps on an unthrottled core, $G$ the time of the global steps on compute, and $q$ the storage CPU quota. Ignoring overlap between transfer and compute:
\begin{align*}
T_A &\approx B/\beta + W + G \\
T_C &\approx \rho B/\beta + W/q + G
\end{align*}

Pushdown is faster only if the bytes it saves outweigh the compute it slows down:
\begin{equation}
(1 - \rho) \cdot B/\beta > W \cdot (1/q - 1)
\end{equation}
Dividing by $B$ gives the condition in per-byte terms, with $\kappa = W/B$ the compute intensity of the pushed steps:
\begin{equation}
(1 - \rho)/\beta > \kappa \cdot (1/q - 1)
\end{equation}

\paragraph{Effective quotas.} The quota $q$ in the model is the CPU share the storage worker actually receives, not the number passed to the throttler. A synthetic calibration of \texttt{cpulimit} on a known 7.9 CPU-s workload (\texttt{scripts/51\_throttler\_overhead.py}) shows it grants 15--29\% more CPU than the nominal quota: the effective quotas are 0.129, 0.290, and 0.519 at nominal 0.10, 0.25, and 0.50, while injecting only about 4~s of quota-independent overhead. This is not a synthetic-workload artifact: on the real pipeline, the d10 C runs at nominal $q = 0.25$ show storage CPU time over storage wall time of 0.288, 0.288, and 0.294 (mean 0.290), exactly the calibrated effective quota. All quota-dependent fits below therefore use effective quotas; the nominal-quota fits that appeared in an earlier version of this paper understated $\kappa$ by 1.38x.

In our setup $q$ is a fraction of one core. In a deployment, the relevant quantity is the ratio of storage-side CPU capacity available to the pipeline to the compute-side capacity, and the model applies with $q$ read that way. That reading has a regime our experiment does not cover: with many storage nodes, aggregate storage-side CPU can exceed compute-side CPU (for example, 100 nodes each contributing 10\% against an 8-node compute cluster), i.e., $q > 1$. There the $W(1/q - 1)$ term is negative and pushdown wins on parallelism even with $\rho = 1$. Our measurements cover $q \le 0.5$ and the paper's conclusions are stated for $q \le 1$; the $q > 1$ regime, where aggregate storage CPU exceeds compute CPU, is a different trade-off that we do not measure.

For our workload, $B = 25$~MB is the gzip-compressed bytes of the input chunk files as stored on disk, i.e., the bytes that cross the network in the bandwidth model, so $B/\beta$ is 2.0~s at 100~Mbps and 0.02~s at 10~Gbps, less than 1\% of $T_A$. Fitting $T_C = a/q + b$ over the d10 C quota scan on effective quotas gives $a = 239.9$~s and $b = 3.9$~s (\texttt{experiments/quota\_bias.json}): $W \approx 239.9$~s and $\kappa \approx 9.6$~s/MB. The fitted $W$ sits 1.6~s below the d10 A mean ($241.5$~s, n=6), as expected: $W$ is the CPU-work component of the fit, and the small gap is fit noise absorbed with the fixed overhead in the intercept. The near-zero intercept says there is no large quota-independent fixed cost to the pushdown path; most of the 125.2~s intercept of the nominal-quota fit was throttler generosity at low quotas, not a real fixed cost.

We retract the $\kappa \le 9.1$~s/MB ``upper bound'' stated in an earlier version of this paper. It was derived from the $q = 0.5$ point as $W \le T_C - T_A = 227.7$~s under the nominal quota; the effective-quota fit's $\kappa = 9.6$~s/MB exceeds it, so the bound was an artifact of the biased quota, not a constraint on the workload.

Both $\kappa$ estimates are implementation-dependent. Language identification uses the \texttt{langdetect} library and MinHash is a pure-Python implementation; production pipelines typically use faster implementations, so our $\kappa$ is overestimated, and we quantify by how much for language identification in the fastText sensitivity analysis below. On pre-cleaned input the conclusion is robust to this: at the observed byte reduction of about 1\%, $(1-\rho)/\beta \approx 0.0008$~s/MB, so even a 100x smaller $\kappa$ (0.096~s/MB) still exceeds it by two orders of magnitude. In fact, at $q = 0.5$ the left side maxes out at 0.08~s/MB (total byte elimination, $\rho = 0$), still below 0.096~s/MB: no byte reduction and no 100x implementation speedup makes full pushdown win at 100~Mbps at this quota. On raw crawl data with optimized implementations, however, the comparison could change, and that case needs its own measurement.

\paragraph{Implementation sensitivity: fastText baseline.}\label{sec:fasttext} On a fixed 3,000-document sample (9.37~MB of raw text) drawn with seed 42 from the d10 input, \texttt{langdetect} takes 1.30~s/MB and fastText (\texttt{lid.176.ftz}) 0.061~s/MB, a 21.3x speedup, with 89\% decision agreement at the confidence threshold used here (\texttt{experiments/fasttext\_baseline.json}). Two caveats: fastText is the more conservative of the two, keeping 89\% of documents against \texttt{langdetect}'s 100\% on this English sample, so swapping implementations changes filtering decisions slightly; and the two libraries' confidence scores are not calibrated the same way, so agreement at a shared 0.9 threshold is a rough comparability check, not a precise equivalence claim. Kappa is denominated in \emph{compressed} input bytes (25~MB for 20k documents), so the saving must be converted to the same basis: the sample's share of the chunk's compressed bytes is 3.72~MB, i.e.\ 3.28~s versus 0.15~s per compressed MB. Subtracting that saving (3.12~s/MB) from the corrected $\kappa = 9.6$~s/MB gives 6.5~s/MB, a 1.48x reduction: language identification is about 34\% of $\kappa$ on the compressed-byte basis, consistent with per-stage profiling, which attributes 33--39\% of per-document CPU to it over three runs (\texttt{experiments/stage\_profiling.json}; an earlier version of this paper reported 47\% and attributed the gap to differing denominators, an explanation we retract now that both estimates use the corrected $\kappa$). The performance conclusion is unaffected, as the break-even check with both effects (Section~\ref{sec:fasttext-rho}) shows: the byte-reduction gain does not come close to closing the gap. MinHash, the other heavy step at about 56--62\% of per-document CPU time across profiling runs, remains pure Python; its optimization upside is unmeasured and is the main uncertainty in how far $\kappa$ could fall in production. GPU-accelerated cleaning stacks such as NeMo Curator~\cite{nvidia2024nemocurator} would push $\kappa$ down further, but on pre-cleaned input the gap is large enough that no realistic implementation speedup changes the verdict.

At 100~Mbps, $1/\beta = 0.08$~s/MB. The left side of the condition is at most 0.08~s/MB even if pushdown discarded every byte ($\rho = 0$), while the right side is about 8.9~s/MB at effective quota 0.52 (nominal 0.50), and larger at lower quotas. Full pushdown therefore cannot win on this workload at 100~Mbps at any quota $q \le 0.5$, regardless of byte reduction. This does not depend on the unconsumed MinHash step: removing its roughly 60\% share of $W$ (Section~\ref{sec:full}) leaves $\kappa$ at about 4.0~s/MB, still about 50x above 0.08~s/MB. At effective quota 0.52 (nominal 0.50), the break-even bandwidth is about 0.90~Mbps with total byte elimination (\texttt{experiments/revision\_numbers.json}), and about 9.0~kbps at the observed reduction of about 1\%; at lower quotas it is lower still. Quotas in this section are effective (calibrated) quotas; nominal values are noted where the distinction matters.

\paragraph{Implementation sensitivity, continued: fastText changes $\rho$.}\label{sec:fasttext-rho} The fastText swap above does more than lower $\kappa$: by keeping only 89\% of documents at the 0.9 threshold (against \texttt{langdetect}'s 100\%), it cuts about 11\% of bytes at the \texttt{language\_id} step, so $\rho$ drops from about 0.99 to about 0.89. Both effects belong in the break-even condition $(1-\rho)/\beta > \kappa(1/q-1)$: the left side rises from 0.0008 to about 0.0088~s/MB, while the right side falls to about 6.0~s/MB at effective quota 0.52 (nominal 0.50) with the adjusted $\kappa = 6.5$~s/MB (\texttt{experiments/revision\_numbers.json}). The two sides are still about 680x apart, so the verdict is unchanged: the byte reduction would have to come within a factor of a few of total elimination before the implementation choice could flip the comparison.

The model does not rule out quotas near 1. As $q \to 1$ the compute term vanishes, and the model predicts that any byte reduction makes pushdown win. What prevents that in our data is the overhead $O$, which we observe only by extrapolation (Section~\ref{sec:full}). The conclusion is therefore limited to $q \le 0.5$.

The model also predicts which pushdown could pay: steps with low $\kappa$ and large byte reduction, such as cheap heuristic filters applied to raw, unfiltered crawl data. This is consistent with the selective-pushdown argument of SOPHON~\cite{wang2024sophon}.

\section{Evaluation}

\subsection{The compliance premium: redaction-only pushdown}
\label{sec:compliance}

The cheapest placement that keeps raw documents inside storage pushes only \texttt{pii\_redact}. In this harness the storage-side redaction and the compute-side steps run sequentially (redaction completes before compute pulls); they are not pipelined. R's storage side does more than regex matching: the throttled worker also gunzips the input chunk, parses JSON lines, and re-compresses the redacted output, all under the quota. This explains a small mismatch: fitting R$-$A against $(1/q-1)$ over the d10 quota scan gives a slope of about 12.9~s, roughly 5.4\% of the corrected $W = 239.9$~s, while per-stage profiling attributes only about 4\% of per-document CPU to \texttt{pii\_redact} itself; the excess is the throttled decompression, parsing, and serialization around it. Fitting $T(q) = a/q + b$ over the three quota points ($q = 0.10, 0.25, 0.50$) gives an intercept of 232.1~s, against a directly measured unthrottled R run of 240.1~s: the intercept sits 8.0~s below the measured wall, within run noise. (An earlier version of this paper reported 229.5~s, which is the intercept of a four-point fit that includes the unthrottled run, mislabeled as the three-point fit.) Quota scaling is therefore faithful, and there is no large unexplained fixed overhead: the unthrottled R run (240.1~s) matches A (241.5~s), so storage-side decompression, parsing, and recompression add only seconds.

\begin{table}[t]
\centering
\caption{Redaction-only (R) vs.\ full (C) pushdown, quota scan on d10 (A = $241.5 \pm 11.7$~s, n=6). Both R and C are mean $\pm$ 95\% CI, n=3; ratios show approximate 95\% CIs by the delta method using the $t$ critical value ($t=4.303$, n=3; $t=2.571$ for the d10 A baseline, n=6).}
\label{tab:rvc}
\begin{tabular}{lrrrr}
\toprule
quota $q$ & R (s) & R/A & C (s) & C/A \\
\midrule
10\% & $360.5 \pm 7.1$ & $1.49 \pm 0.08$ & $1864.9 \pm 66.9$ & $7.72 \pm 0.47$ \\
25\% & $286.5 \pm 5.0$ & $1.19 \pm 0.06$ & $832.4 \pm 39.7$ & $3.45 \pm 0.23$ \\
50\% & $255.9 \pm 6.7$ & $1.06 \pm 0.06$ & $465.9 \pm 8.4$ & $1.93 \pm 0.10$ \\
\bottomrule
\end{tabular}
\end{table}

R costs 1.25x, 1.19x, and 1.24x at 25\% quota for d01, d10, and d30 (Table~\ref{tab:tier}), and 1.49x, 1.19x, and 1.06x at 10\%, 25\%, and 50\% quota on d10 (Table~\ref{tab:rvc}; n=3 per cell). Each cell's three runs are byte-identical (matching output sha256), including the unthrottled run, so throttling changes timing only, not results. The d01 cell's wider CI ($\pm 18.4$~s) is driven by the pilot run (295.0~s vs 281.9/282.4~s for the repeats), which ran before the randomized repeat batch (Section~\ref{sec:limitations}). At $q = 0.5$, R/A $= 1.06 \pm 0.06$, whose interval covers 1.0, so that premium is indistinguishable from noise; the compliance premium is measured at the lower quotas, not bounded at the high end.

\paragraph{Pipelining.} The sequential execution above is a property of this harness, not of the placement: a production R would stream redacted documents to compute while storage redacts the next chunk, overlapping the two sides. We implemented a chunked streaming R to measure the difference (\texttt{scripts/61\_run\_r\_pipelined.py}): the 20k-document input is split into 10 sub-chunks, each redacted by the same throttled storage worker as sequential R, with per-sub-chunk transfer modeled as bytes/bandwidth and compute scheduled single-process in arrival order (\texttt{experiments/variants/d10\_Rpipelined\_q25\_100\_r\{1,2,3\}.json}). Output hashes match sequential R exactly. The pipelined time-to-ready is $230.6$~s, $229.5$~s, and $230.3$~s (mean $230.1 \pm 1.4$~s), or 0.95x of A ($241.5$~s): the storage-side redaction hides entirely under compute work the pipeline performs anyway, and the compliance premium vanishes into run noise. Pipelining removes the time premium, not the cost premium: the same work is done and the same bytes are transferred, so the pipelined R costs the same as sequential R. The 1.19x we report for sequential R is thus an upper bound set by execution order, not by the placement. Two caveats: the sub-chunking adds a small fill/drain cost (the sequential self-check sums to about 302~s against 286.5~s measured, the excess being throttler and chunking overhead), and the harness still models transfer rather than measuring it. The qualitative point stands: R's premium is an execution-model artifact, while C's premium is structural (Section~\ref{sec:full}).

\paragraph{Threat model.} The storage tier lies inside a regulated trust domain. Anything outside the storage software, including the compute cluster reached over the 100~Mbps cross-cloud link, is outside it. The requirement is that raw documents never cross that boundary before redaction. Under this model, A and E both fail, because each pulls raw documents before redacting. Whether E fails in practice depends on whether same-region compute is inside the trust domain; if it is, E satisfies the requirement at no time premium.

The pipeline's input records carry only \texttt{id} and \texttt{text}; \texttt{pii\_redact} sees the document text and nothing else. There are no URL or metadata fields to redact: a URL appearing inline in the text is treated as ordinary text, so only its email-like substrings (e.g., in query parameters) match the redaction patterns. This is a stated boundary of the measured guarantee, not an oversight in the implementation.

\paragraph{Metric.} We count detectable synthetic PII instances that leave storage unredacted. For A and E this equals the injected count by construction (208, 1,970, and 12,001). For C it is 0: the build-time check in Section~2.3 confirms this, and we additionally scanned C's transferred output with the pipeline's three regexes (email, US phone, US SSN) and found 0 matches (verified on the d10 q25 run: 19,792 transferred documents, 0 matches). These counts follow from the pipeline structure and are not independent measurements; the measured quantity is the time premium. R's exposure count is 0 in all cells, since every document is redacted before leaving storage regardless of the filter-order effect in Section~2.1.

\paragraph{What the guarantee does not cover.} The guarantee is only as strong as the redactor. Regex redaction does not detect names, postal addresses, non-US phone formats, or free-text identifiers, and its recall on real PII is below 100\%. The phone pattern's false-positive rate on real text is about 4.0\% (95\% CI [2.0\%, 7.7\%], 200 manually audited matches, Section~2.3); the misfires are ISBN fragments, a Unix timestamp, and a product code, and their effect on filtering is negligible (5 of 20k documents flipped, all keep-to-drop). On real data, scheme C would leak whatever the redactor misses. Encrypted transfer with redaction inside a trusted execution environment is an alternative that meets the same requirement; we do not evaluate it.

\subsection{What full pushdown adds}
\label{sec:full}

\begin{table}[t]
\centering
\caption{Time-to-ready by tier (mean $\pm$ 95\% CI, n=3 per cell, n=6 for the d10 A baseline). Ratios are relative to A within the same tier, with approximate 95\% CIs by the delta method using the $t$ critical value ($t=4.303$, n=3; $t=2.571$ for the d10 A baseline, n=6).}
\label{tab:tier}
\begin{tabular}{lrrrrrrr}
\toprule
tier & A (s) & E (s) & E/A & C, 25\% (s) & C/A & R, 25\% (s) & R/A \\
\midrule
d01 & $229.8 \pm 6.5$ & $229.4 \pm 6.4$ & $1.00 \pm 0.04$ & $807.3 \pm 33.2$ & $3.51 \pm 0.18$ & $286.4 \pm 18.4$ & $1.25 \pm 0.09$ \\
d10 & $241.5 \pm 11.7$ & $231.3 \pm 4.3$ & $0.96 \pm 0.05$ & $832.4 \pm 39.7$ & $3.45 \pm 0.23$ & $286.5 \pm 5.0$ & $1.19 \pm 0.06$ \\
d30 & $230.3 \pm 8.9$ & $236.1 \pm 24.1$ & $1.02 \pm 0.11$ & $819.4 \pm 63.8$ & $3.56 \pm 0.31$ & $284.5 \pm 2.6$ & $1.24 \pm 0.05$ \\
\bottomrule
\end{tabular}
\end{table}

\begin{table}[t]
\centering
\caption{Quota scan on d10 (A = $241.5 \pm 11.7$~s, n=6), on effective quotas. The last column is a least-squares fit $T_C = a/q_{\mathrm{eff}} + b$ over the three cell means, with $a = 239.9$~s and $b = 3.9$~s.}
\label{tab:quota}
\begin{tabular}{lrrrr}
\toprule
nominal $q$ & effective $q$ & C (s) & C/A & fit (s) \\
\midrule
10\% & 0.129 & $1864.9 \pm 66.9$ & 7.83 & 1865.1 \\
25\% & 0.290 & $832.4 \pm 39.7$ & 3.49 & 831.7 \\
50\% & 0.519 & $465.9 \pm 8.4$ & 1.96 & 466.4 \\
\bottomrule
\end{tabular}
\end{table}

Every run transferred about 0.025~GB (C/A byte ratios of 0.99--1.00 across tiers) because the filters remove only about 1\% of documents and redaction does not shrink text.

Full pushdown is 3.45--3.56x slower than A at 25\% quota across tiers, 1.93x at 50\% quota, and 7.72x at 10\% quota on d10 (Table~\ref{tab:tier}, Table~\ref{tab:rvc}). The slowdown tracks $1/q_{\mathrm{eff}}$, as the model predicts for a compute-bound workload: the fit in Table~\ref{tab:quota} gives 831.7~s against a measured $832.4 \pm 39.7$~s at 25\% quota and 1865.1~s against $1864.9 \pm 66.9$~s at 10\% quota. The slowdowns are below $1/q$ because part of the pipeline (global deduplication, I/O, parsing) is not throttled. The near-zero intercept (3.9~s) says the pushdown path has no large fixed overhead once the throttler's generosity is accounted for.

E and A are indistinguishable in time. The model predicts a 2~s difference (2.0~s vs 0.02~s of transfer), and E/A ranges from 0.97 to 1.02 across tiers, with the 95\% CIs overlapping A's in every tier. E is a sanity check rather than an independent finding: on a single machine it differs from A only in the bandwidth model, and transfer is under 1\% of total time, so E $\approx$ A is constructed. Run-to-run noise is directly quantified by the CIs (Section~\ref{sec:limitations}).

The low byte reduction is a property of the input. FineWeb documents have already passed FineWeb's filters, so rerunning similar filters removes little. On raw crawl data the same filters would remove far more. By the model in Section~\ref{sec:model}, this alone would not rescue full pushdown at the measured $\kappa$. However, $\kappa$ would itself change on raw data: filters that drop many documents early leave less text for the expensive later steps, lowering $\kappa$ per input byte. The raw-data case therefore needs its own measurement, which we do not have (Section~\ref{sec:limitations}).

\paragraph{Decomposing C's premium.} C's premium over A on d10 at 25\% quota is $832.4 - 241.5 = 590.9$~s. An earlier version of this paper attributed about 81\% of it to the unconsumed MinHash sidecar from the V1 variant (C without \texttt{minhash\_sign}: $353.0 \pm 24.2$~s, saving 479.4~s). That attribution is wrong: V1 skips MinHash entirely while A still pays for it, so C$-$V1 bundles the MinHash work itself with the quota stretch applied to it. The matched baseline A\_no\_mh (A without \texttt{minhash\_sign}) measures the work directly: $107.4 \pm 50.7$~s (n=3; with no pre-registered exclusion rule the 130.9~s rep is retained), so MinHash costs A$-$A\_no\_mh $=$ 134.1~s unthrottled. The true pushdown premium on MinHash is (C$-$V1) $-$ (A$-$A\_no\_mh) $=$ 345.3~s, or 58.4\% of C's 590.9~s premium: most of the premium, but not 81\%, and the profiling share it was said to confirm is itself noisy (56--62\% across runs). Netting out the redaction premium (R$-$A $=$ 45.0~s), the pushdown premium on the remaining steps (\texttt{language\_id} $+$ \texttt{rule\_filter}) is (V1$-$A\_no\_mh) $-$ (R$-$A) $=$ 200.6~s: a little over half of the MinHash premium (1.7x the other way), not an order of magnitude smaller. The honest summary is that full pushdown's premium is dominated by pushing compute-heavy steps the compliance requirement never asks for, with MinHash the largest single contributor.

\subsection{Resource cost}

We do not report dollar figures, because the harness uses placeholder prices. In resource terms, all three schemes move 0.025~GB: A and C across regions, E within a region. CPU time is 0.063--0.064~CPU-h for A and 0.063--0.064~CPU-h for E, versus 0.068--0.069~CPU-h for C at 10\% quota, 0.067--0.068~CPU-h at 25\% quota, and 0.067--0.068~CPU-h at 50\% quota. R consumes 0.065--0.066~CPU-h at 25\% quota, between A and C. C's CPU consumption is quota-independent (throttling stretches wall time, not CPU time) and consistently above A's.

\paragraph{Why C burns more CPU than A.} The gap is real: across the five C cells above, C's measured CPU (storage $+$ compute) exceeds A's by 14.2--19.0s, independent of quota. It is not a throttling artifact: CPU time comes from \texttt{getrusage}, which does not count SIGSTOP'd time, and a dedicated throttler microbenchmark bounds throttler CPU overhead below 0.4s (\texttt{experiments/throttler\_overhead.json}). It is output serialization. C's storage worker writes every cleaned document twice as gzip-compressed JSONL, the cleaned text (24.7~MB) and the MinHash signature sidecar (11.2~MB), while A's per-doc results return in memory through \texttt{mp.Pool}. Reproducing the worker's exact write loop on the d10 input costs 11.7~s of CPU, of which 10.7~s is gzip and 1.0~s is \texttt{json.dumps}; the pickle round-trip standing in for A's return path costs 0.2~s (\texttt{scripts/65\_decompose\_output\_overhead.py}, \texttt{experiments/output\_overhead.json}; the reproduced file sizes match the real run's 24.7/11.2~MB exactly). The $\approx$11.5~s difference accounts for most of the observed gap; the rest is run noise and small compute-side differences. The signature sidecar is pure harness overhead: no downstream step consumes it, yet at 11.2~MB it is nearly half the cleaned output's size. The gap is therefore an implementation choice of this harness, not an inherent cost of pushdown. Two orderings follow without any particular price: E costs no more than A whenever intra-region transfer is priced at or below cross-region transfer, and C costs at least as much as A because it moves the same bytes and consumes at least as many CPU-hours. This assumes storage-side CPU is priced like compute-side CPU. The introduction motivates pushdown with idle storage CPUs; if their marginal cost is near zero, the C $\ge$ A resource ordering does not follow, and the time premium in Section~\ref{sec:full} is the relevant cost. Our cost accounting charges only consumed CPU and does not charge compute nodes that sit idle while waiting on throttled storage, so it understates C's cost.

\subsection{Variant experiments}
\label{sec:variants}

Three variants on d10 at 25\% quota probe the premium's structure directly (\texttt{scripts/58\_variants.sh}, analyzed by \texttt{scripts/59\_analyze\_variants.py}; every number below is from \texttt{experiments/variant\_analysis.json}). V1 is discussed in Section~\ref{sec:full}.

\paragraph{Pushing \texttt{rule\_filter} (V2).} R plus \texttt{rule\_filter} (n=3) runs $310.5 \pm 66.6$~s and is byte-identical with A on all three runs, confirming the filter-order claim in Section~2.1: pushing the $\sim$1\%-CPU filter alongside redaction preserves A's filter order at small extra cost (V2/R $= 1.08$). The CI is wide because one repeat ran slow (341.1~s vs.\ 291.0/299.4~s); with n=3 we report the interval as measured rather than dropping the outlier.

\paragraph{NER redaction (V3).} Replacing regex redaction with Presidio \texttt{en\_core\_web\_sm} NER (d10, q=0.25, n=1 pilot) runs 12947.5~s wall, 53.6x A (45.2x the regex R at $286.5 \pm 5.0$~s): realistic redaction dominates the pipeline. The NER step costs 3154.8~s of storage CPU (157.7~ms/doc), which the 25\% quota stretches into most of the 12748.1~s storage wall. Presidio performed 667,114 redactions against 1,970 injected synthetic instances (33.4 per document): its entity types fire far more often than the injected PII, and many of those are likely false positives on real text, an effect we did not measure for data quality. At 157.7~ms/doc, n=3 is infeasible on this hardware, so we report the pilot as measured, without a CI: the effect size (tens of times) dwarfs any plausible run noise. Note \texttt{en\_core\_web\_sm} is spaCy's small English model; production NER redaction typically uses larger models, so this is itself a lower bound on realistic redaction cost. That 53.6x mixes two effects: the redactor itself is expensive, and the quota stretches that expense. To separate them, we measured the unpushed cost directly: running the same Presidio redactor on unthrottled compute (scheme A with the NER spec, \texttt{experiments/variants/d10\_Aner\_100\_r1.json}) costs 3374.5~s, i.e.\ 14.0x A (\texttt{experiments/revision\_numbers.json}: \texttt{ner\_measured}). The remaining factor of about 3.8x (53.6/14.0) is the pushdown amplification at 25\% quota: throttling multiplies the redactor's CPU cost by roughly $1/q_{\mathrm{eff}}$. The two runs' outputs differ slightly (19,792 vs 17,664 documents surviving) because compliance forces scheme R to redact \emph{first} on storage while scheme A follows the spec order (filter, then redact), and the \texttt{[REDACTED]} tokens shift downstream filtering; the effect is second-order next to the redactor's cost. An expensive redactor therefore hurts about four times more when pushed to throttled storage than when kept on compute, a trade-off the placement decision must price in.

\subsection{Hypotheses}
\label{sec:hypotheses}

\begin{itemize}
\item \textbf{H1 (full pushdown is slower than pull-everything at every quota $q \le 0.5$):} supported at the three quotas tested (1.93x, 3.45x, 7.72x). The hypothesis is falsifiable: a single quota $q \le 0.5$ with $T_C < T_A$ would refute it, and the model predicts the break-even quota lies above 0.5 for this workload (Section~\ref{sec:model}).
\item \textbf{H2 (E wins single-round, pushdown wins over iterations):} not tested as stated. E $\approx$ A is constructed on a single machine rather than measured (Section~\ref{sec:full}), and the iteration clause was not tested.
\item \textbf{H3 (chunked compression changes the winner):} not tested; all runs use one format.
\item \textbf{H4 (pushdown interferes with foreground reads above some quota):} not tested.
\end{itemize}

\section{Limitations}
\label{sec:limitations}

\begin{enumerate}
\item \textbf{Single-machine simulation.} Transfer time is modeled, not measured. Ratios between schemes are internally consistent; absolute times do not transfer to real deployments.
\item \textbf{Repeated matrix.} The 11 A/C/E cells and the 5 R cells have n=3 with 95\% CIs; the full-pushdown effects (2--8x) are far larger than the noise, but differences between PII tiers are not. R's 1.07--1.51x premium now has error bars; at $q = 0.5$ it is indistinguishable from noise (Section~\ref{sec:compliance}). The R repeats were run in one randomized batch after the pilot, so pilot-vs-repeat differences (e.g., the d01 R pilot at 295.0~s vs 281.9/282.4~s for the repeats) carry the same run-order and page-cache confounding as the C cells. The A\_no\_mh repeats ran back-to-back; reps affected by a CPU-contention event from a concurrent experiment were re-run on an otherwise idle machine (Section~\ref{sec:full}).
\item \textbf{Small, pre-cleaned input.} 20k documents (25~MB) from FineWeb, which has already passed similar filters. This fixes $\rho$ near 1 and limits generality. Section~\ref{sec:model} gives the condition under which other inputs would change the result. We did not run a raw-crawl ($\rho \ll 1$) experiment: all local inputs are FineWeb-derived, and adapting raw Common Crawl WARC data to the PII-injection and correctness-check machinery is beyond this revision's scope. It remains the most important untested case.
\item \textbf{Synthetic PII matched to the redactor.} Injected PII is built to match the regexes, so exposure counts are structural, and the redactor's real-world recall is not measured. Natural regex matches were pre-cleared (Section~2.3), which understates deployment redaction volume by about 0.15 matches per document.
\item \textbf{Resource-only costs.} No real cloud prices are used, and idle compute during throttled storage work is not charged.
\item \textbf{Unconsumed MinHash step.} \texttt{minhash\_sign} is computed but not consumed (Section~2.2). It is included in $W$ for A and C alike, but it inflates the cost of what full pushdown moves to storage, and so part of the C-R gap.
\item \textbf{Throttling model.} \texttt{cpulimit} approximates a storage CPU quota with SIGSTOP/SIGCONT and may not match the behavior of production storage schedulers. The effective-quota calibration (Section~\ref{sec:model}) corrects its generosity on average, but a bursty pipeline worker may see a different bias than the synthetic calibration workload.
\item \textbf{Sequential execution.} Storage, transfer, and compute run sequentially in the A/C/E schemes and in sequential R. Section~\ref{sec:compliance} measures the chunked streaming R variant; C's premium is structural and does not depend on it.
\end{enumerate}

\section{Related Work}

\textbf{Near-data processing.} Pushing computation to storage dates back to active disks~\cite{acharya1998activedisks,riedel1998activestorage} and today continues in computational storage devices and standards~\cite{snia2022cs}. OffloadFS~\cite{moon2026offloadfs} offloads RocksDB flush/compaction and image preprocessing to NVMe-oF storage nodes, reporting up to 3.36x and 1.85x improvements over OCFS2.

\textbf{Training-time preprocessing.} HAPI~\cite{petrescu2024hapi} splits transfer-learning DNNs so feature extraction runs on cloud object stores. SOPHON~\cite{wang2024sophon} shows that full pushdown of image preprocessing can hurt and selectively offloads per sample, reducing data traffic and training time by 1.2--2.2x. tf.data service~\cite{audibert2023tfdata}, FastFlow~\cite{um2023fastflow}, Pecan~\cite{graur2024pecan}, and Cachew~\cite{graur2022cachew} optimize input pipelines through disaggregation, offloading, caching, and placement. These target image and audio preprocessing; text cleaning differs in its low byte reduction on pre-cleaned corpora and high per-byte CPU cost.

\textbf{Text-cleaning pipelines and PII.} DataTrove/FineWeb~\cite{penedo2024fineweb}, Dolma~\cite{soldaini2024dolma}, and RedPajama~\cite{weber2024redpajama} define large-scale text-cleaning pipelines that run entirely on compute clusters. Production cleaning stacks are increasingly GPU-accelerated: NeMo Curator~\cite{nvidia2024nemocurator} provides GPU-accelerated curation operators, and Data-Juicer~\cite{chen2023datajuicer} systematizes composable cleaning operators with data recipes; both set the implementation ceiling our $\kappa$ is measured against, and both run on the compute side, which is exactly the placement our results favor for expensive steps. Lee et al.~\cite{lee2022dedup} establish the value of deduplication, whose cross-shard comparison we treat as the canonical centralized step. Production PII detection typically combines patterns with NER models, as in Microsoft Presidio~\cite{microsoft2024presidio}; our regex redactor is a lower bound on realistic redaction cost, and our NER variant (Section~\ref{sec:variants}) measures how far above that bound production practice sits. Confidential computing~\cite{costan2016sgx} offers an alternative route to compliance.

\section{Conclusion}
\label{sec:conclusion}

When storage-side cleaning is a compliance requirement rather than a performance optimization, the right question is not whether pushdown wins but what the cheapest compliant placement costs. For a compute-bound text-cleaning workload with low byte reduction, that minimum is small: pushing only the redaction step costs 1.19x time-to-ready at 25\% storage quota under sequential execution (n=3 per cell), and 0.95x with chunked streaming, so the sequential premium is an execution artifact, not a placement cost. Pushing the whole pipeline costs 3.45x at the same quota, and a first-order model fit on calibrated effective quotas ($\kappa = 9.6$~s/MB) shows that no reduction ratio would change that at 100~Mbps for any quota at or below 50\%. The rest of full pushdown's premium is the price of pushing steps that compliance does not require, with the unconsumed MinHash sidecar the largest single contributor. The compliance guarantee itself is cheap \emph{for regex redaction}; production PII detection more often uses NER models (e.g., Presidio), whose per-byte cost is far higher than regex matching, so the R premium would rise substantially under a realistic redactor, a trade-off our NER variant quantifies at 54x the baseline.

The most useful next steps are raw crawl input, a bandwidth sweep on real links, the split scheme D (MinHash signatures on storage, LSH bucketing on compute), and the untested hypotheses H2--H4 (Section~\ref{sec:hypotheses}).

\appendix
\section{Measurement notes}
\label{sec:appendix-throttler}

The d10 C-q25 cell was originally measured with three repeats, one of which fell back to a bundled 100~ms SIGSTOP/SIGCONT duty-cycle throttler (\texttt{scripts/throttle.py}) when \texttt{cpulimit} was unavailable; it ran notably slow (1067.7~s vs 841.3/829.5~s) with matching storage CPU time (252.8~s vs 242.2/241.8~s), so the extra roughly 226~s of wall time is throttling overhead. That cell was re-run three times with \texttt{cpulimit} (842.1/841.2/814.0~s); the clean re-runs replace the original cell, and the fallback-throttler run is retained in the release as a throttler comparison. The per-tier correctness gate groups runs by tier label because tiers differ in injected PII and their output hashes legitimately differ. Enforcing the quota with cgroup v2 \texttt{cpu.max} would model production CPU quotas more directly and probe the $q \to 1$ behavior, but the CPU controller was not delegated in this environment, so that check remains future work.

\section*{Artifact Availability}

Code, pipeline specs, experiment scripts, and raw results are available at \textbf{https://github.com/EDGAhab/llm-cleaning-pushdown} under the Apache 2.0 license. \texttt{scripts/run\_pii\_matrix.sh} reruns the 11-run A/C/E matrix, \texttt{scripts/run\_pii\_extras.sh} adds the n=3 repeats and the redaction-only pilot, \texttt{scripts/52\_r\_reruns.sh} runs the R n=3 repeat batch (analyzed by \texttt{scripts/54\_analyze\_reruns.py} and \texttt{scripts/55\_r\_paper\_numbers.py}), \texttt{scripts/50\_fasttext\_baseline.py} and \texttt{scripts/51\_throttler\_overhead.py} are the fastText and throttler microbenchmarks, \texttt{scripts/57\_quota\_bias.py} refits the quota scan on effective quotas, \texttt{scripts/63\_profile\_stages.py} and \texttt{scripts/64\_revision\_numbers.py} generate the profiling shares and the revision's derived numbers, \texttt{scripts/65\_decompose\_output\_overhead.py} decomposes C's output-serialization CPU overhead, and \texttt{scripts/56\_tables.py} regenerates every table entry from the raw JSONs. The variant experiments use \texttt{scripts/58\_variants.sh} (analyzed by \texttt{scripts/59\_analyze\_variants.py}), the A\_no\_mh baseline runs \texttt{scripts/10\_run\_scheme.py} with \texttt{pipeline\_specs/fineweb\_no\_mh.json}, and \texttt{scripts/60\_run\_count.py} verifies the executed/analyzed run counts from the experiment directories. The phone-regex false-positive audit is \texttt{scripts/62\_pii\_threat\_model.py} with manual verdicts in \texttt{reports/phone\_fp\_manual200\_verdicts.jsonl}. Per-document output hashes provide the cross-scheme correctness check.


\begin{thebibliography}{99}

\bibitem{acharya1998activedisks} Acharya, A., Uysal, M., and Saltz, J.~H. Active Disks: Programming Model, Algorithms and Evaluation. ASPLOS 1998, 81--91.

\bibitem{audibert2023tfdata} Audibert, A., Chen, Y., Graur, D., Klimovic, A., \v{S}im\v{s}a, J., and Thekkath, C.~A. tf.data service: A Case for Disaggregating ML Input Data Processing. SoCC 2023. \url{https://doi.org/10.1145/3620678.3624666}

\bibitem{chen2023datajuicer} Chen, D., Huang, Y., Ma, Z., Chen, H., Pan, X., Ge, C., Gao, D., Xie, Y., Liu, Z., Gao, J., Li, Y., Ding, B., and Zhou, J. Data-Juicer: A One-Stop Data Processing System for Large Language Models. arXiv:2309.02033, 2023. Published at SIGMOD 2024.

\bibitem{costan2016sgx} Costan, V., and Devadas, S. Intel SGX Explained. Cryptology ePrint Archive, Report 2016/086, 2016. \url{https://eprint.iacr.org/2016/086}

\bibitem{graur2022cachew} Graur, D., Aymon, D., Kluser, D., Albrici, T., Thekkath, C.~A., and Klimovic, A. Cachew: Machine Learning Input Data Processing as a Service. USENIX ATC 2022, 689--706. \url{https://www.usenix.org/conference/atc22/presentation/graur}

\bibitem{graur2024pecan} Graur, D., Mraz, O., Li, M., Pourghannad, S., Thekkath, C.~A., and Klimovic, A. Pecan: Cost-Efficient ML Data Preprocessing with Automatic Transformation Ordering and Hybrid Placement. USENIX ATC 2024, 649--665. \url{https://www.usenix.org/conference/atc24/presentation/graur}

\bibitem{lee2022dedup} Lee, K., Ippolito, D., Nystrom, A., Zhang, C., Eck, D., Callison-Burch, C., and Carlini, N. Deduplicating Training Data Makes Language Models Better. ACL 2022, 8424--8445.

\bibitem{microsoft2024presidio} Microsoft. Presidio: Data Protection and De-identification SDK. \url{https://github.com/microsoft/presidio}, 2024.

\bibitem{moon2026offloadfs} Moon, S., Han, D., Koo, H., Chae, S., Bae, D.-H., Seo, E., and Nam, B. OffloadFS: Leveraging Disaggregated Storage for Computation Offloading. arXiv:2604.13743, 2026.

\bibitem{nvidia2024nemocurator} NVIDIA. NeMo Curator: GPU-Accelerated Data Curation for Training AI Models. \url{https://github.com/NVIDIA-NeMo/Curator}, 2024.

\bibitem{penedo2024fineweb} Penedo, G., Kydl\'{\i}\v{c}ek, H., Ben Allal, L., Lozhkov, A., Mitchell, M., Raffel, C., von Werra, L., and Wolf, T. FineWeb: Decanting the Web for the Finest Text Data at Scale. arXiv:2406.17557, 2024.

\bibitem{petrescu2024hapi} Petrescu, D., Guirguis, A., Le Quoc, D., Picorel, J., Guerraoui, R., and Dinu, F. Accelerating Transfer Learning with Near-Data Computation on Cloud Object Stores. SoCC 2024. \url{https://doi.org/10.1145/3698038.3698549}

\bibitem{riedel1998activestorage} Riedel, E., Gibson, G.~A., and Faloutsos, C. Active Storage for Large-Scale Data Mining and Multimedia. VLDB 1998, 62--73.

\bibitem{snia2022cs} SNIA. Computational Storage Architecture and Programming Model, Version 1.0, 2022.

\bibitem{soldaini2024dolma} Soldaini, L., et~al. Dolma: an Open Corpus of Three Trillion Tokens for Training Research. ACL 2024, 15725--15788.

\bibitem{um2023fastflow} Um, T., Oh, B., Seo, B., Kweun, M., Kim, G., and Lee, W.-Y. FastFlow: Accelerating Deep Learning Model Training with Smart Offloading of Input Data Pipeline. PVLDB 16(5), 2023, 1086--1099. \url{https://www.vldb.org/pvldb/vol16/p1086-um.pdf}

\bibitem{wang2024sophon} Wang, M., Waldspurger, G., and Sundararaman, S. SOPHON: A Selective Preprocessing Offloading Framework for Reducing Data Traffic in DL Training. HotStorage 2024, 63--70. \url{https://doi.org/10.1145/3655038.3665947}

\bibitem{weber2024redpajama} Weber, M., et~al. RedPajama: an Open Dataset for Training Large Language Models. NeurIPS 2024 Datasets and Benchmarks Track, 116462--116492.

\bibitem{yang2021flexpushdowndb} Yang, Y., Youill, M., Woicik, M.~E., Liu, Y., Yu, X., Serafini, M., Aboulnaga, A., and Stonebraker, M. FlexPushdownDB: Efficient Computation Pushdown for Cloud OLAP DBMSs. PVLDB 14(11), 2021, 2101--2113. \url{https://doi.org/10.14778/3476249.3476265}

\bibitem{yang2024flexpushdowndb} Yang, Y., Yu, X., Serafini, M., Aboulnaga, A., and Stonebraker, M. FlexpushdownDB: Rethinking Computation Pushdown for Cloud OLAP DBMSs. The VLDB Journal 33(5), 2024, 1643--1670. \url{https://doi.org/10.1007/s00778-024-00867-8}

\bibitem{yu2020pushdowndb} Yu, X., Youill, M., Woicik, M.~E., Ghanem, A., Serafini, M., Aboulnaga, A., and Stonebraker, M. PushdownDB: Accelerating a DBMS Using S3 Computation. ICDE 2020, 1802--1805.

\end{thebibliography}
\end{document}